\documentclass[sigconf]{acmart}

\setcopyright{none}
\acmDOI{}
\acmISBN{}
\acmConference[ChinaVis 2026]{The 13th China Visualization and Visual Analytics Conference}{July 19--22, 2026}{Guiyang, China}
\acmBooktitle{The 13th China Visualization and Visual Analytics Conference (ChinaVis 2026)}
\acmYear{2026}
\copyrightyear{2026}
\graphicspath{{figures/}}

\begin{document}

\title{CHCVis: An Interactive Visual Analytics System for Multi-Source Cultural Heritage Cross-Validation}

\author{Haozhong Liu}
\affiliation{%
  \institution{State Key Laboratory of CAD\&CG, Zhejiang University}
  \city{Hangzhou}
  \state{Zhejiang}
  \postcode{310058}
  \country{China}}

\author{Anzhen Li}
\affiliation{%
  \institution{State Key Laboratory of CAD\&CG, Zhejiang University}
  \city{Hangzhou}
  \state{Zhejiang}
  \postcode{310058}
  \country{China}}

\author{Tianqi Wang}
\affiliation{%
  \institution{State Key Laboratory of CAD\&CG, Zhejiang University}
  \city{Hangzhou}
  \state{Zhejiang}
  \postcode{310058}
  \country{China}}

\author{Xiaoyan Gu}
\affiliation{%
  \institution{State Key Laboratory of CAD\&CG, Zhejiang University}
  \city{Hangzhou}
  \state{Zhejiang}
  \postcode{310058}
  \country{China}}

\author{Yixia Zheng}
\affiliation{%
  \institution{State Key Laboratory of CAD\&CG, Zhejiang University}
  \city{Hangzhou}
  \state{Zhejiang}
  \postcode{310058}
  \country{China}}

\author{Huiru Chen}
\affiliation{%
  \institution{State Key Laboratory of CAD\&CG, Zhejiang University}
  \city{Hangzhou}
  \state{Zhejiang}
  \postcode{310058}
  \country{China}}

\author{Wei Zhang}
\authornote{Corresponding author.}
\affiliation{%
  \institution{School of Computer and Computing Science, Hangzhou City University}
  \city{Hangzhou}
  \state{Zhejiang}
  \postcode{310015}
  \country{China}}

\author{Yu Zhao}
\authornote{Corresponding author.}
\affiliation{%
  \institution{College of Media and International Culture, Zhejiang University}
  \city{Hangzhou}
  \state{Zhejiang}
  \postcode{310058}
  \country{China}}

\renewcommand\shortauthors{Liu et al.}

\begin{abstract}
The integrated analysis of multi-source and multimodal cultural heritage data is of great significance for uncovering potential historical connections and enhancing the overall understanding of cultural heritage studies. However, traditional cross-validation processes among cultural heritage resources, such as historical documents and artifacts, rely heavily on experts' prior knowledge and require substantial human effort and time, making it difficult to discover latent relationships among cultural heritage entities. To address this issue, this paper proposes CHCVis, an interactive cross-validation system. First, the system categorizes artifact data from the Chinese Iconography Thesaurus (CIT) and constructs a multi-source artifact association knowledge graph centered on hierarchical features. By integrating local visual features, high-level semantic features, and semantic associations from historical texts, a multi-level cultural heritage association computation method is developed to automatically recommend artifacts and historical materials with potential correlations. Meanwhile, the system incorporates multimodal Vision-Language Models (VLMs) and Retrieval-Augmented Generation (RAG) to achieve interpretive traceability for multiple artifacts and historical documents. At the visual analytics level, the system employs interactive feature chord diagrams and local feature segmentation techniques to provide interpretable representations of shared features and association evidence among different cultural heritage entities. Expert interviews and case studies demonstrate that the proposed system effectively improves the efficiency and interpretability of multi-source cultural heritage analysis, while providing a generalizable research paradigm for cultural heritage cross-validation.
\end{abstract}


\maketitle

\section{Introduction}

The integrated analysis of multi-source cultural heritage data is important for revealing processes of historical change, uncovering latent cultural associations, and supporting interdisciplinary research~\cite{ref01}. As the digitization of cultural heritage advances, effectively integrating and leveraging multi-source, multimodal data to address different research questions has become one of the key challenges in the field~\cite{ref02}. Traditional approaches largely rely on domain experts manually comparing historical documents and artifacts to uncover latent relationships in large volumes of heterogeneous data. This process depends heavily on experts' prior knowledge and experience. It is inefficient, requires substantial time and human effort, and struggles to meet the demands of large-scale data analysis.

In recent years, advances in large language models, multimodal learning, and visual analytics have gradually shifted the processing of multi-source cultural heritage data toward intelligent and digital approaches~\cite{ref03}. Existing research can broadly be divided into two directions. On the one hand, information-processing methods for multi-source cultural heritage data continue to emerge, addressing tasks such as cultural heritage classification, reasoning about uncertain data, and data completion~\cite{ref05,ref06}. On the other hand, digital humanities researchers have increasingly focused on using visualizations and interactive systems to present complex analytical processes and their results to users, thereby assisting experts in exploration and decision-making~\cite{ref04,ref17}.

Although existing work has extensively explored multi-source cultural heritage, systematic analyses specifically addressing cultural heritage cross-validation remain relatively limited. For example, Zhao et al.~\cite{ref04} integrated images from stone reliefs and descriptions of visitation rituals in bamboo slips to vividly explain the culture and scenes surrounding the practice of ``a subject stating one's name before the ruler.'' This illustrates the idea of cross-validation. However, systematic support for establishing interpretable cross-validation relationships among different cultural heritage resources is still lacking.

Our preliminary expert interviews and requirements analysis revealed that researchers care about the analysis of individual data sources as well as how data from different cultural heritage resources, particularly artifacts and historical documents, can mutually corroborate and explain one another. We therefore define cultural heritage cross-validation at two levels: (1) features exhibited by different artifacts can support and validate one another, forming a more reliable chain of interpretation, and (2) the same historical textual content can be reflected in and corroborated by multiple artifacts.

To address these issues, we propose Cultural Heritage Cross-Validation Visualization (CHCVis), an interactive visual analytics system for multi-source cultural heritage cross-validation. The system combines visual features, semantic features, and historical text associations to automatically recommend and analyze associations between artifacts and historical documents. It presents shared features and association evidence among different cultural heritage resources through visualizations such as feature chord diagrams and local feature segmentation. Our core contributions are as follows:

\begin{enumerate}
  \item We propose an interpretable and traceable multimodal visual analytics method for multi-source data to address the problem of cross-validation of multi-source data in cultural heritage research.
  \item We develop a visual analytics framework that supports the cross-validation process, enabling iterative exploration of artifact associations through intelligent interaction and visually presenting association evidence between historical documents and artifacts.
  \item Through case analyses in real cultural heritage research scenarios and expert interviews, we validate the value of the exploration process and provide a scalable visual analytics paradigm for multi-source cultural heritage research.
\end{enumerate}

\section{Related Work}
\subsection{Multi-Source Cultural Heritage Data Processing}

With the development of cultural heritage digitization, researchers have begun to focus on the integrated modeling and analysis of multi-source, multimodal cultural heritage data. Lu et al.~\cite{ref05} and Rei et al.~\cite{ref06} use cross-modal attention mechanisms and multimodal fusion with knowledge graphs, respectively, to jointly model images, texts, and structured data in support of cultural heritage classification, retrieval, and metadata organization. Some studies further introduce deep learning, multimodal reasoning, and knowledge-enhanced methods~\cite{ref07}. Research on artistic data includes affective language, multi-task artistic data analysis, artwork synthesis, and aesthetic analysis~\cite{ref41,ref42,ref43,ref44}. General-purpose visual representation learning also provides a technological foundation~\cite{ref45,ref46,ref47,ref48}. For example, Duan et al.~\cite{ref08} combine visual fragments and textual context for ancient character restoration and image generation. Cao et al.~\cite{ref09} use a knowledge-enhanced graph attention network to model relationships among multi-source evidence for multimodal fact verification.

\subsection{Visual Analytics for Cultural Heritage}

In recent years, visual analytics methods have gradually been applied to digital humanities and cultural heritage research to support the exploration and analysis of complex relationships. Prior work on exploratory cultural collection interfaces, serendipitous information seeking, and investigative visual analytics provides relevant perspectives~\cite{ref29,ref30,ref31,ref32}. In spatiotemporal relationship analysis, LSN-VA~\cite{ref10} analyzes the evolution of relationships among ancient literati through dynamic social network modeling and multiview interaction, while LiteratiPath~\cite{ref11} combines spatiotemporal visualization with migration pattern analysis to explore large-scale migration processes of Song Dynasty literati. In the exploration of knowledge associations, Zhang et al.~\cite{ref12} constructed a knowledge graph-based system for analyzing cohorts of historical figures, supporting relationship discovery and hypothesis validation. Wang et al.~\cite{ref13} constructed a network of ceramic color associations to help researchers discover latent patterns in cultural heritage. For LLM-assisted knowledge interpretation, ACPAS~\cite{ref14} integrates visual element processing and historical source tracing algorithms with an agent-based approach to support expert-led authentication of ancient paintings. CultiVerse~\cite{ref15} introduces LLMs into the interpretation of Chinese paintings, enhancing emotional and cultural understanding of Chinese paintings across cultural backgrounds.

\subsection{Cultural Heritage Cross-Validation}

The idea of cross-validation in cultural heritage research originated in Wang Guowei's ``dual-evidence method''~\cite{ref16}, which emphasizes improving the reliability of historical research through mutual corroboration between excavated artifacts and transmitted historical texts. Subsequently, methods such as the ``triple-evidence method'' further expanded evidence sources and emphasized the relationships and mutual corroboration among different types of historical materials. Long~\cite{ref16} points out that the multiple-evidence method is essentially a method of corroboration, whose core is to construct chains of association using evidence from different sources.

In concrete historical research, Zhao et al.~\cite{ref04} cross-analyzed visitation rituals of the Qin and Han dynasties by combining stone reliefs, bamboo slips, and historical documents, demonstrating the multiple relationships among images, objects, and texts. Trinkl et al.~\cite{ref17} further used cross-modal retrieval and visualization to explore associations between decorative patterns and vessel forms of ancient Greek pottery. Overall, existing research provides an important foundation for multi-source cultural heritage modeling, visual exploration, and mutual corroboration of historical materials. However, three limitations remain. First, most systems focus on a single data source or an individual analysis task and lack a continuous analytical workflow centered on the artifact--artifact--historical document evidence chain. Second, cross-modal recommendations often lack traceable local visual evidence, making it difficult to explain why artifacts are similar. Third, semantic explanations generated by LLMs or VLMs can introduce unverifiable inferences if they lack constraints from historical document retrieval. CHCVis addresses these limitations by organizing local features, overall semantics, and historical document retrieval results within a unified interactive visual analytics framework.

\section{Requirements Analysis}
\subsection{Research Motivation}

Cross-validation in cultural heritage research typically relies on researchers' experience to manually retrieve and compare materials~\cite{ref18}. For instance, researchers need to repeatedly switch among different catalogs, databases, and historical documents, progressively establishing relationships from image content, artifact features, and textual descriptions. This process requires substantial time and human effort and depends heavily on the researchers' own knowledge backgrounds and research experience~\cite{ref19}. When the objects of study expand to large-scale, multi-source, multimodal cultural heritage data, traditional methods are even less capable of supporting sustained exploratory analysis.

With the development of cultural heritage digitization, an increasing number of artifact images, structured labels, and ancient documents are being digitally preserved~\cite{ref01}. Latent relationships between data from different sources also offer new possibilities for digital humanities research. However, existing work focuses more on similar-object retrieval, classification, or unimodal analysis, with limited effective support for how researchers progressively establish relationships, understand evidence, and form chains of interpretation around cross-validation. In real research processes in particular, researchers are concerned with which artifacts are similar, why they are similar, and whether these relationships can be further corroborated by historical documents.

To understand the requirements of real research scenarios, we conducted preliminary experiments and semi-structured interviews with two long-term collaborators, digital humanities experts E1 and E2. E1 is an associate professor with 18 years of experience in Song Dynasty history research, and E2 is a PhD with six years of experience in Ming and Qing Dynasty literature research. The interviews focused on methods for establishing associations between artifacts and historical documents, the basis for judging evidence, and difficulties encountered during the analysis process. Each interview lasted approximately one hour and twenty minutes. We aimed to explore an approach that combines multimodal association computation with interactive visual analytics to help researchers conduct cultural heritage cross-validation more efficiently.

\subsection{Design Requirements}

Established research on visual analytics interaction, task abstraction, and visualization design informs the broader design context~\cite{ref33,ref34,ref35,ref36,ref38,ref39,ref40}. Based on the expert interviews and preliminary experiments, we identified the following design requirements.

\textbf{R1. Support cross-source cultural heritage association computation.} Researchers want the system to automatically discover latent relationships between artifacts and between artifacts and historical documents beyond manual retrieval. Cultural associations often simultaneously involve multiple levels of information, including local image elements, overall style, and textual semantics. The system therefore needs a multimodal association mechanism across images, features, and historical texts to support latent relationship discovery.

\textbf{R2. Support interpretable associations with multi-level evidence.} Experts generally agreed that association analysis in cultural heritage research must present similar results together with the explicit evidence from which those associations are formed. Examples include the local features shared by different artifacts and the historical textual content that corresponds to visual scenes. E1 noted, ``Researchers care more about why an association occurs than simply receiving a ranking of results.'' The system therefore needs to provide interpretable representations of visual features, local regions, and textual evidence.

\textbf{R3. Support expert-led interactive exploration.} Real research processes often evolve dynamically. Researchers typically adjust their analytical directions continually based on intermediate findings. The system therefore needs to enable researchers to dynamically inspect, filter, and adjust association results and conduct ongoing exploration around intermediate discoveries.

\textbf{R4. Support visualization of the cross-validation process.} Experts want to simultaneously observe relationships among artifact images, shared features, and historical texts within a unified framework. Especially when multiple evidence sources are involved, researchers need to intuitively understand how different types of information form mutually corroborating relationships. The system therefore needs to integrate multi-source data through visualization and intuitively present the cross-validation process among cultural heritage resources.

\section{System Methods}
\subsection{Data Sources and Preprocessing}

\begin{figure*}[t]
  \centering
  \includegraphics[width=\textwidth]{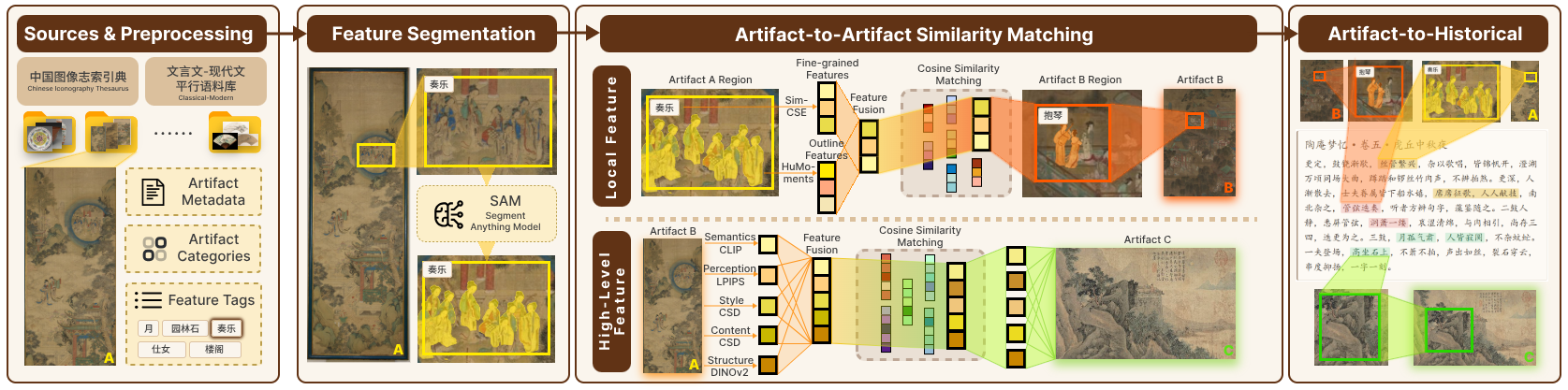}
  \caption{The system workflow of CHCVis.}
  \Description{Four stages present data sources and preprocessing, feature segmentation, artifact-to-artifact similarity based on local features and high-level semantics, and artifact-to-historical-document similarity.}
  \label{fig:workflow}
\end{figure*}

The technical workflow of CHCVis is shown in Figure~\ref{fig:workflow}. The data used in this study are sourced from the Chinese Iconography Thesaurus (CIT)~\cite{ref20}. This dataset integrates cultural heritage data from five museums, including the National Palace Museum in Taipei, China, and the Victoria and Albert Museum, comprising 12,893 artworks and 17,419 features. Each artifact has multiple corresponding feature labels describing its visual content and cultural semantics.

In the data preprocessing stage, we extracted the images and feature labels of all artifacts and manually divided them by artifact type into eight categories: mounted fans, calligraphy and model calligraphy, paintings, furniture, objects, rubbings, stationery, and textiles and clothing. Feature labels in CIT are organized into a hierarchical tree with two levels, major-category features and minor-category features. For example, the major category ``Society and Culture'' contains finer-grained semantic features such as ``Clothing, Food, Housing, and Transportation--Music-making/Marriage'' and ``Festivals and Entertainment--Games/Seasons.''

Based on this structure, we constructed multi-level relationships of artifact category--artifact object--major-category feature--minor-category feature and further organized them into a knowledge graph. In this structure, the system can associate artifact objects from different categories around a given feature.

\subsection{Feature Segmentation Algorithm}

Features in cultural heritage typically correspond to local visual elements in artifacts, and combinations of different features collectively reflect the thematic content and cultural semantics of an artifact. Intuitively presenting regions corresponding to features in artifact images therefore helps researchers quickly understand image content and feature distributions.

Object detection and instance segmentation approaches provide related technical context~\cite{ref49,ref50,ref51}. Based on the feature labels in CIT, we adopt SAM (Segment Anything Model)~\cite{ref21} to perform automatic feature segmentation on artifact images. First, Grounding DINO~\cite{ref22} locates target regions in images according to label semantics. SAM then generates pixel-level masks of the corresponding targets for fine-grained feature segmentation.

To quantify the visual importance of different features within an artifact, we further model the number and area of feature regions. Let the feature set of an artifact be $F=\{f_1,f_2,\ldots,f_n\}$. For any feature $f_k$, SAM generates a set of pixel-level masks for the corresponding targets. Considering local noise at pixel boundaries, we calculate the convex hull region of each mask and use the convex hull area as an estimate of the target region area. Let $N_k$ be the number of targets corresponding to feature $f_k$. The visual weight of feature $f_k$ in the image is defined as:

\begin{equation}
  V_{f_k}=\alpha\frac{S_{f_k}}{\sum_{j=1}^{n}S_{f_j}}
  +(1-\alpha)\frac{N_k}{\sum_{j=1}^{n}N_j}.
  \label{eq:visual-weight}
\end{equation}

Here, $S_{f_k}$ denotes the visual weight of feature $f_k$ in an individual artifact, and $\alpha\in[0,1]$ is the parameter balancing area and frequency of occurrence. In this study, the default is $\alpha=0.5$, giving the region proportion and occurrence frequency equal influence. This metric uses the convex hull area to reduce fluctuations caused by segmentation boundary noise. However, biases may still arise when targets are occluded, label semantics are overly abstract, or image resolution is low. The system therefore retains segmentation results in the visual interface for expert review.

\subsection{Artifact--Artifact Similarity Association Algorithm}
\label{sec:artifact-similarity}

One important direction in cultural heritage cross-validation is the analysis of relationships among artifacts. Because the similarity between artifacts manifests in local visual elements as well as higher-level information such as style, structure, and semantics, we construct an artifact association algorithm at two levels: local image feature similarity and high-level semantic similarity.

\subsubsection{Local Feature Similarity}

Local feature similarity is primarily used to quantify similarity among artifacts in terms of fine-grained visual elements, comprising feature semantic similarity and contour similarity.

Semantic sentence representations and learned similarity metrics have been studied extensively~\cite{ref52,ref59,ref60}. For feature semantic similarity, we first concatenate each minor-category feature label with its parent major-category name into a short text and encode it as a semantic vector using SimCSE~\cite{ref23}, reducing the ambiguity of features with the same name in different contexts. We then compute the cosine similarity of shared features of two artifacts and weight it using the visual weights obtained from Equation~\eqref{eq:visual-weight}. Let $F$ denote the set of shared features of artifacts $A$ and $B$, and let $e_k^A$ and $e_k^B$ be the semantic vector representations of feature $f_k$ in the two artifacts, respectively. Their feature semantic similarity is defined as:

\begin{equation}
  \operatorname{Sim}(A,B)=
  \frac{\sum_{f_k\in F}V_{f_k}\cdot\cos(e_k^A,e_k^B)}
       {\sum_{f_k\in F}V_{f_k}}.
  \label{eq:feature-similarity}
\end{equation}

For contour similarity, we combine Grounding DINO and SAM to locate and segment corresponding target regions, and then extract target crops according to the specified cropping mode. The system further uses DINOv2~\cite{ref27} to compute cosine similarity of visual features and combines it with Hu moments~\cite{ref56} describing contour shape features to match and rank targets of the same category, ultimately returning the top-$K$ similarity results. This process effectively supports comparative analysis of local visual elements such as decorative patterns, human poses, and object contours.

\subsubsection{High-Level Semantic Similarity}

Beyond local features, artifacts also exhibit high-level semantic associations in style, technique, and overall composition. Neural style transfer research also illustrates the distinction between visual content and style~\cite{ref58}. We therefore further construct a high-level semantic similarity model to comprehensively represent artifacts along five dimensions: semantics, perception, style, content, and structure. The default weights of the five dimensions are 0.3, 0.2, 0.2, 0.15, and 0.15, respectively. These settings are derived from preliminary experiments and expert feedback. Cross-validation tasks primarily require consistency in theme and cultural meaning, so the semantic dimension receives the highest weight. Perception and style directly influence cross-media visual comparisons and receive the next highest weights. Content and structure supplement the representation of principal objects and compositional relationships, avoiding cases where local elements are similar but the overall context is inconsistent. The system also allows weights to be adjusted during subsequent analyses to observe the sensitivity of recommendations to parameter changes.

Specifically, we use CLIP (Contrastive Language--Image Pre-training)~\cite{ref24} to compute joint image--text semantic similarity. It is well suited to capturing themes and cultural semantics. LPIPS (Learned Perceptual Image Patch Similarity)~\cite{ref57} measures perceptual differences such as color and texture. CSD (Content-Style Decomposition)~\cite{ref28} extracts style and content features separately to distinguish artistic forms of expression from principal objects. DINOv2 (Self-Distillation with No Labels v2) extracts label-independent global structural features to characterize composition and spatial organization. Similarities in each dimension are normalized and then combined by a weighted average to obtain high-level semantic similarity.

Finally, the system normalizes both local feature similarity and high-level semantic similarity to $[0,1]$ and linearly fuses them to obtain an overall artifact--artifact association score. By default, the two components have equal weights to retain interpretable shared local evidence and overall semantic filtering capability. When users focus more on fine-grained evidence such as patterns and poses, they can increase the local feature weight. When users focus more on style and thematic consistency, they can increase the high-level semantic weight.

\subsection{Artifact--Historical Document Similarity Association Algorithm}

Correspondences between artifacts and historical documents are also an important component of cultural heritage cross-validation. We therefore combine multimodal vision-language models (VLMs) with retrieval-augmented generation (RAG) to construct an artifact--historical document association algorithm for automatically matching visual content with historical texts.

First, the system jointly inputs artifact images and their corresponding feature labels into Qwen2-VL~\cite{ref25} and generates searchable descriptive texts through multimodal semantic understanding. To reduce the risk of hallucinations, the prompt template requires the model to generate short descriptions following the structure of principal object--scene action--possible cultural semantics, based solely on visible elements in the image and CIT labels. It avoids supplementing these descriptions with dates, character identities, or historical conclusions unsupported by the image or labels. For instance, the system generates a semantic description such as ``a traditional Chinese meticulous-style color painting depicting the bridal procession or the bride's departure in a traditional wedding,'' thus converting visual content into a textual search entry point.

The system then performs semantic retrieval in a historical document database using RAG, based on the generated text and CIT feature keywords. Related information retrieval research includes retrieval-augmented generation, dense passage retrieval, contextualized late interaction, and probabilistic keyword ranking~\cite{ref61,ref62,ref63,ref64}. Historical textual data are sourced from the Classical-Modern Classical Chinese database~\cite{ref26}. With paragraphs as the basic retrieval units, the system returns the original paragraph, its modern Chinese interpretation, the source book title, and semantic similarity, ranking results according to vector similarity plus keyword hit rate. For example, for the aforementioned wedding scene, the system can match the relevant content in the \textit{Book of Rites: The Meaning of the Marriage Ceremony}, ``The bridegroom enters holding a wild goose, ascends the hall after exchanging bows, and bows twice before laying down the goose,'' thereby establishing correspondence between artifact imagery and historical texts.

Finally, to further verify the reliability of matching results, we also compute paragraph-level semantic similarity between artifact descriptions and historical texts. We encode the texts into vectors using SimCSE and measure their semantic consistency using cosine similarity. The system presents historical paragraphs solely as traceable evidence and does not directly generate historical conclusions. Results with low similarity or only a single keyword match are marked as weak associations for further expert judgment.

\section{Visual Design}

The visual design of CHCVis is organized around three consecutive tasks: discovering associations, explaining evidence, and validating historical documents. The artifact retrieval module filters candidate objects from large-scale data. The main artifact analysis and associated artifact modules help users understand recommended results and their feature sources. The artifact cross-validation and historical document cross-validation modules further present shared visual features, local segmentation results, and historical textual evidence in a linked manner, enabling experts to conduct interpretable analysis across artifacts and historical documents within the same interface.

\subsection{Artifact Retrieval Module}

\begin{figure*}[t]
  \centering
  \includegraphics[width=\textwidth]{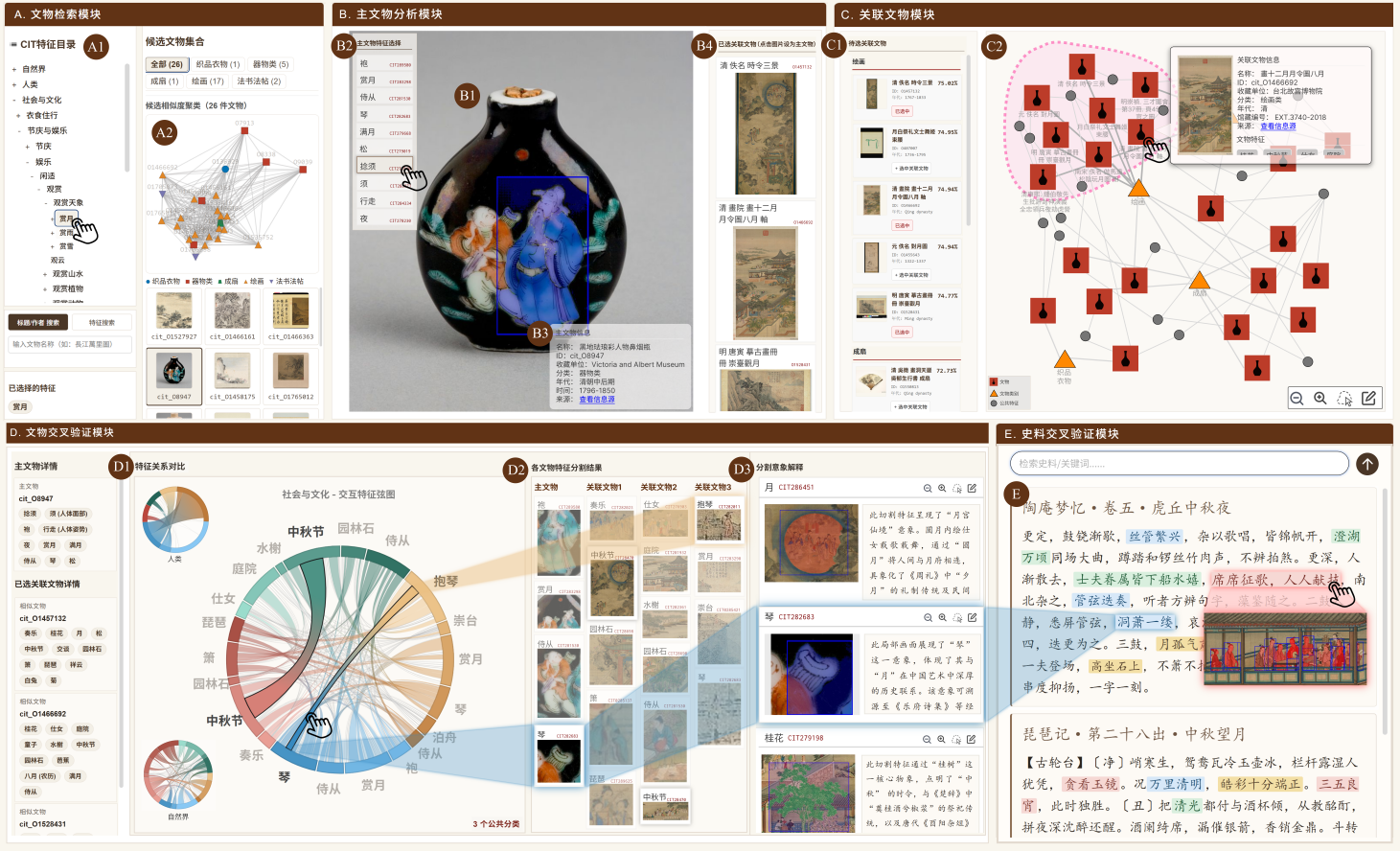}
  \caption{The interface of the CHCVis system.}
  \Description{The original system interface contains five modules: artifact retrieval (A), main artifact analysis (B), associated artifacts (C), artifact cross-validation (D), and historical document cross-validation (E), with a feature chord diagram, highlighted segmented regions, and linked historical passages.}
  \label{fig:interface}
\end{figure*}

As shown in Figure~\ref{fig:interface}, in the artifact retrieval area (A), users can progressively filter items using the multi-level feature catalog from CIT in (A1), or directly search artifact titles, features, and other content. When users select a specific feature, the system performs pairwise calculations between artifacts using the association algorithm described in Section~\ref{sec:artifact-similarity} and returns a set of candidate artifacts.

Dimension reduction and graph layout are established approaches to exploring relationships among high-dimensional objects~\cite{ref53,ref54,ref55}. To help users quickly understand overall relationships among artifacts, in (A2) we present the candidate artifact set using a two-dimensional layout based on a similarity matrix. Specifically, the system constructs a force-directed layout using overall artifact similarity as the attraction between nodes. The higher the similarity, the closer the nodes are to one another. At the same time, different colors and shapes (triangles, squares, and circles) encode artifact categories to differentiate types such as paintings, objects, and textiles. This view is primarily intended to present the relative proximity of candidate artifacts, without implying that the resulting clusters have strict spatial metric significance.

\subsection{Main Artifact Analysis Module}

As shown in the main artifact analysis module (B) in Figure~\ref{fig:interface}, the system provides a large image display and interactive zooming for the main artifact in (B1), and supports overlaying feature segmentation results on the original image. Corresponding feature locations within the artifact are highlighted to help users understand the key visual elements identified by the system. Area (B2) displays feature information of the main artifact, including major categories and their corresponding minor-category features. Users can further interact by selecting a feature, and the system synchronously displays its segmentation result and highlighted region in (B1).

Area (B3) displays detailed artifact information, including the artifact name, category, date, and hyperlink to the information source. Area (B4) displays a list of selected associated artifacts. Users can click any image in this list to switch it to the main artifact and inspect its detailed information.

\subsection{Associated Artifact Module}

To help users understand latent associations among artifacts, the system automatically recommends artifacts with the highest association scores in the associated artifact area (C) and displays relationships among artifacts in (C2) using a hierarchical knowledge graph structure composed of multi-level features.

Area (C1) provides a list of associated artifacts sorted in descending order by artifact major category and similarity values, displaying artifact thumbnails, categories, shared features, similarity scores, and other information.

Area (C2) organizes association information using the hierarchical structure of artifact category--artifact object--major-category feature--minor-category feature. The first level displays the artifact category and thematic tendencies, the second level presents candidate artifact nodes and their proximity relationships based on similarity, and the third and fourth levels expand shared major-category and minor-category features, respectively. When a user clicks a node, the system further displays shared features, similarity information, and specific association evidence between the selected artifact and other artifacts, helping users gradually understand the association logic among artifacts. Users can explore associations through the knowledge graph or quickly select target artifacts from the list to enter the subsequent cross-analysis process.

\subsection{Artifact Cross-Validation Module}

The artifact cross-validation module (D) displays artifact--artifact relationships and serves as the core analysis area of the cross-validation process. The system mainly uses feature chord diagrams and comparisons of feature segmentation results to present correspondences among shared features of different artifacts.

Users can view a feature chord diagram for the selected major-category feature in (D1), such as ``Society and Culture'' or ``Natural Landscapes.'' Each arc represents a minor-category feature, and its arc length is proportional to the number of features. Each chord length represents the association degree of minor-category features among the associated artifacts, and its width is proportional to the degree of similarity, intuitively revealing the feature association structure among the artifacts.

When users interact with a feature in the chord diagram, area (D2) synchronously displays segmentation results for the corresponding minor-category feature, including feature crops, highlighted regions, and their specific locations in the original artifact images. Meanwhile, the system provides corresponding feature descriptions in area (D3), helping users understand the evidence underlying associations among artifacts from both image details and semantic perspectives.

\subsection{Historical Document Cross-Validation Module}

The historical document cross-validation module (E) displays relationships between artifacts and historical documents, namely how descriptions in historical texts are reflected in different artifacts.

The system retrieves corresponding historical passages from the historical document database for the main artifact and each selected artifact, highlighting textual segments that are semantically consistent with the artifact content. The highlight colors match the color encoding of arcs corresponding to artifacts in the chord diagram in (D1), intuitively presenting correspondences between artifact images and historical descriptions.

\section{System Evaluation}
\subsection{Case Study 1: Cross-Validation of Multi-Source Buddhist Cultural Imagery Heritage}

To validate the effectiveness of CHCVis for cultural heritage cross-validation, we invited expert E1, who has 18 years of experience in Song Dynasty history research, to analyze artifacts with Buddhist themes. E1 has long investigated the visual expression of Buddhist imagery in the Song Dynasty and sought to explore whether Buddhist imagery across different media exhibits stable shared features and how these features form mutually corroborating relationships across artifacts.

E1 first selected the Northern Song Dynasty painting \textit{The Tathagata Preaching the Dharma} as main artifact N1 in the artifact retrieval module (A) for analysis. This work exhibits a typical Song Dynasty religious painting style and contains several religious features, including ``Shakyamuni,'' ``preaching the Dharma,'' ``seated meditation,'' ``lotus pedestal,'' and ``bodhisattva.'' The system automatically segmented and highlighted these features in area (B), helping E1 quickly locate key visual elements such as the main Buddha figure, lotus pedestal, and groups of disciples.

The system then automatically recommended multiple associated artifacts across different media in the similar artifact association module (C). In the knowledge graph in area (C2), E1 discovered that textile artifact N2 and object artifact N3 formed strong associations with N1. Meanwhile, the recommendation list in area (C1), ranked by degree of association, further recommended mounted fan artifact N4 and calligraphy/model calligraphy artifact N5.

\begin{figure}[t]
  \centering
  \includegraphics[width=\columnwidth]{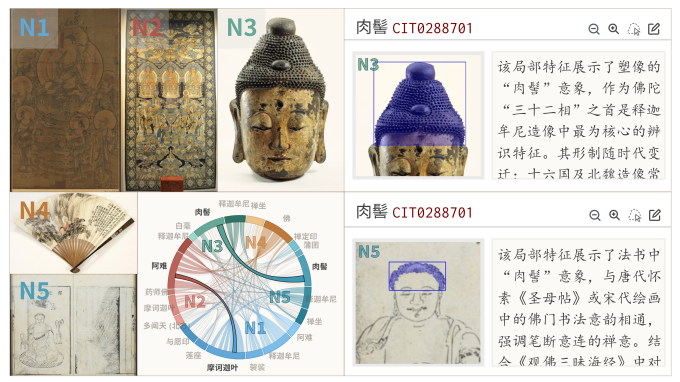}
  \caption{Process of E1 verifying Buddhist cultural imagery.}
  \Description{Artifacts N1 through N5 and their shared religious features appear in a chord diagram. Highlighted regions and corresponding feature descriptions compare the ushnisha of artifacts N3 and N5.}
  \label{fig:buddhist}
\end{figure}

As shown in Figure~\ref{fig:buddhist}, in the artifact cross-analysis module (D), E1 chose to view the feature chord diagram for the major-category feature ``Religion.'' The results showed that N1 and N2 formed strong connections in features depicting Buddhist figures such as ``Shakyamuni,'' ``Ananda,'' and ``Mahakasyapa,'' while N3 and N5 showed notable associations in Buddha form features such as ``ushnisha,'' ``urna,'' and ``seated meditation.'' E1 believed that these shared features demonstrated a high degree of consistency across Buddhist imagery in different media in figure forms, religious composition, and visual symbols.

Furthermore, the system synchronously displays local segmentation results for corresponding features in area (D2). When E1 selected features such as ``ushnisha'' and ``Shakyamuni,'' the system highlighted the head and main body regions of Buddha images in different artifacts, respectively. Through comparison, E1 found that the Buddha images across different media maintained relatively stable visual conventions in head structure, posture, and the expression of religious symbols, reflecting uniformity throughout the long-term transmission of Buddhist imagery.

In the historical document cross-analysis module, the system further associated N1, N2, and N5 with descriptions of ``Shakyamuni,'' ``bodhisattva,'' and ``worshipping the Buddha'' in \textit{Youxue Qionglin: Buddhism, Daoism, Ghosts, and Spirits}, highlighting the relevant texts. In particular, ``The Tathagata Shakya is Muni, originally the patriarch who attained Buddhahood,'' corresponds to the central Shakyamuni Buddha images in N1 and N5. ``Bo means universal, and sa means deliverance'' corresponds to the grouped composition of bodhisattvas, disciples, and protectors surrounding the principal Buddha in N1 and N2. ``Whether called the upper realm or a Buddhist temple, all are places of the Buddha'' echoes the ritualistic scenes of Buddha lands and symmetrical religious compositions in N1 and N2.

Through the above analysis, E1 believed that the system could help researchers quickly discover shared visual features among Buddhist artifacts across different media and further reveal the stable visual conventions formed by these features throughout historical transmission. In this exploration of Buddha forms, group compositions, and religious scenes, CHCVis organized information previously dispersed among paintings, objects, textiles, and documents into interpretable chains of association. It thereby supported cross-media corroboration research on Buddhist imagery and validated the stable transmission and continuity of Song Dynasty Buddhist imagery across different cultural heritage resources.

\subsection{Case Study 2: Cross-Validation of Mid-Autumn Moon-Viewing Imagery and Scenes}

To validate the effectiveness of CHCVis in cultural scene and historical artistic conception analysis, we invited expert E2, who has six years of experience in Ming and Qing Dynasty literature research, to conduct a case study. E2 has long focused on seasonal writing about the Mid-Autumn Festival and moon viewing in Ming and Qing Dynasty literature. E2 wished to explore common modes of expression of Mid-Autumn scenes, literati activities, and festive atmospheres across different cultural heritage resources and how this visual content forms mutually corroborating relationships with literary texts.

E2 first selected the Qing Dynasty object \textit{Black-Ground Enamel Snuff Bottle with Figures} (M1) as the main artifact for exploration, and subsequently selected the Qing Dynasty painting \textit{Three Seasonal Scenes} (M2), the Qing Dynasty work \textit{Twelve Months: Eighth Month} (M3), and the Ming Dynasty copy by Tang Yin of \textit{Viewing the Moon from a High Terrace} (M4) in area (C).

To better understand the scene relationships among these artifacts, E2 selected the features ``Society and Culture'' and ``Nature'' in the artifact cross-analysis module (D) for interactive analysis. As shown in Figure~\ref{fig:interface}, the feature chord diagram generated by the system showed extensive connections between M2 and M3 in features such as ``Mid-Autumn Festival,'' ``courtyard,'' ``garden rocks,'' ``osmanthus,'' and ``full moon,'' presenting a typical festive banqueting atmosphere overall. In contrast, M1 and M4 shared more features such as ``moon viewing,'' ``qin,'' ``distant mountains,'' and ``stroking the beard/standing (human posture),'' emphasizing the artistic conception of moon viewing in an elegant literati residence.

After further interaction with the chord diagram, the system synchronously presented the corresponding local feature segmentation results in area (D2). E2 found that the visual focus of M2 and M3 was concentrated on courtyards, pavilions, gatherings of people, and banqueting spaces, giving the scenes a clear sense of collective festivity. M4, meanwhile, created a quieter landscape atmosphere through expansive negative space, distant mountains, and a solitary moon. Although M1, as an object, has limited pictorial space, its combination of an elderly man, a young attendant, a qin, and a full moon strongly echoed the literati moon-viewing scene in M4. ``Moon viewing is a seasonal activity that also gradually evolved into an artistic cultural conception imbued with literati aesthetics,'' E2 remarked.

\begin{figure}[t]
  \centering
  \includegraphics[width=\columnwidth]{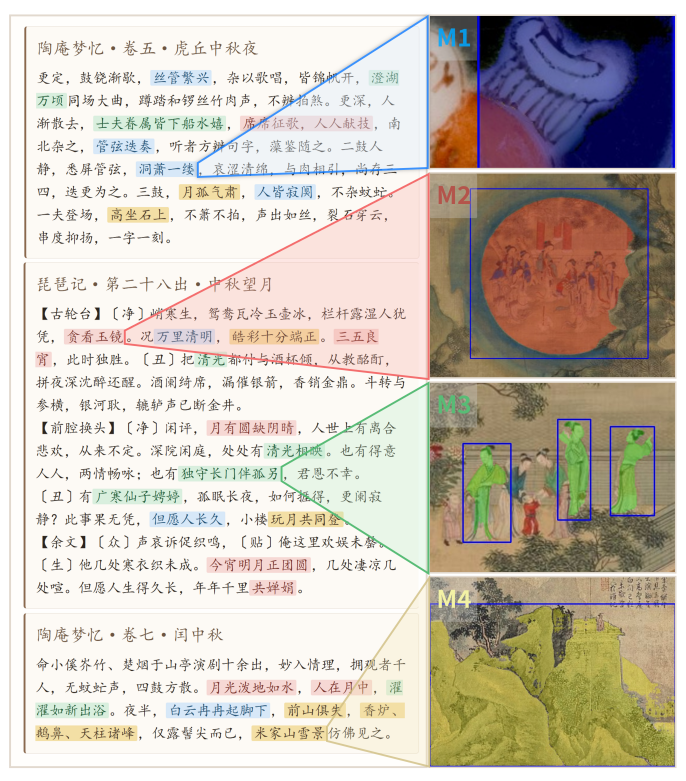}
  \caption{Process of E2 exploring different expressions of Mid-Autumn moon viewing during the Ming and Qing dynasties.}
  \Description{Highlighted passages from historical literary texts are linked by colored lines to four artifact regions labeled M1, M2, M3, and M4, including the moon, figures, and landscape features.}
  \label{fig:mid-autumn}
\end{figure}

Synthesizing the analysis results, E2 concluded that seasonal themes such as the Mid-Autumn Festival and moon viewing during the Ming and Qing dynasties formed two relatively stable types of cultural scenes across different cultural heritage resources. One emphasizes collective festive banqueting atmospheres, while the other emphasizes the literati artistic conception of moon viewing and individual emotional expression. Through feature associations, scene comparisons, and linkage with historical documents, CHCVis validated the consistent expression and transmission of artistic conceptions of Mid-Autumn culture in visual imagery and literary texts during the Ming and Qing dynasties.

\subsection{Expert Evaluation}

Expert feedback is an established approach to evaluating visualization systems in a domain context~\cite{ref37}. After completing the case analyses, we invited E1 and E2 to participate in structured interviews conducted through an online meeting lasting approximately 30 minutes. The interviews focused on whether the system supported cross-source association discovery, whether recommendation results were interpretable, whether historical document matches were credible, and which results needed expert correction. Both experts agreed that CHCVis could effectively support cross-source association analysis and cross-validation in cultural heritage research, helping researchers more efficiently discover latent relationships among artifacts and historical documents. The evaluation in this study was primarily based on expert case analyses, with a limited sample size. The findings therefore mainly illustrate the system's usability and inspirational value in real research workflows, rather than generalizable effectiveness in a large-sample statistical sense.

\textbf{(1) Unified analytical framework.} The experts believed that the system could integrate artifact features, visual content, and historical texts into a unified analytical framework, facilitating sustained exploratory analysis compared to traditional approaches reliant on manual retrieval and comparison. E2 stated, ``The system proactively presents some latent associations that were easily overlooked in the past, and the evidence underlying these associations is clearly visible.''

\textbf{(2) Interpretable association visualization.} The experts believed that visualizations such as feature chord diagrams, highlighted local segmentation, and linkage with historical documents enhanced the interpretability of association analysis, enabling researchers to more intuitively understand shared features and scene relationships among artifacts.

\textbf{(3) Interactive exploration support.} The experts also noted that the system supported dynamic filtering and sustained exploration, consistent with the actual step-by-step discovery and validation workflow in digital humanities research, and helped improve the efficiency of cross-source cultural heritage analysis.

At the same time, the experts identified several limitations of the system.

\textbf{(1) Limited support for abstract semantics.} Both E1 and E2 pointed out that the current analytical process still depends substantially on existing feature labels and semantic descriptions, and provides limited support for certain abstract cultural meanings, emotional expressions, and complex historical contexts.

\textbf{(2) Historical document interpretation depends on expert knowledge.} Some historical document association results still require further judgment and interpretation in conjunction with domain knowledge. E1 noted, ``The system can help researchers quickly establish leads for associations, but deeper meanings and accurate historical interpretations still require expert involvement.''

\textbf{(3) Failure modes of automatic recommendation.} The experts pointed out that image segmentation errors, overly broad abstract labels, semantic differences between ancient and modern texts, and VLM description biases can all result in recommendations of weakly associated artifacts or historical documents. Therefore, the system presents original image regions, shared features, and historical document sources simultaneously, allowing experts to identify and exclude unreliable results.

\section{Discussion and Conclusion}

This paper presents CHCVis, an interactive visual analytics system for multi-source cultural heritage cross-validation. Centered on the challenge of cross-validation in cultural heritage research, the system combines local visual features, high-level semantic associations, and historical text semantic retrieval to automatically analyze associations among artifacts and historical documents. Meanwhile, visualization designs including a multi-level feature knowledge graph, interactive feature chord diagrams, and local feature segmentation provide interpretable representations of the associations between different cultural heritage resources and their supporting historical evidence. Compared with traditional research approaches that depend on manual retrieval and comparison based on experience, CHCVis emphasizes the use of interactive visual analytics to support researchers in gradually exploring, validating, and constructing associations. The case analyses and expert evaluation demonstrate that the system effectively supports cross-source cultural heritage cross-validation in the selected research scenarios and provides a scalable visual analytics approach for multimodal association analysis in digital humanities research.

Meanwhile, CHCVis has several limitations. First, the current evaluation relies primarily on in-depth case studies involving two experts and is insufficient to demonstrate the generalizability of the system across all cultural heritage tasks. Second, association analysis depends substantially on existing feature labels and semantic descriptions, with limited support for abstract cultural meanings, metaphorical expressions, and complex historical contexts. Third, VLM descriptions and historical text semantic matching may be affected by image quality, differences between textual periods, and semantic drift, and still require expert review. Finally, the existing visual design mainly focuses on displaying static associations and lacks an effective representation of the dynamic evolution of cultural imagery over time. In future work, we plan to introduce finer-grained multimodal semantic understanding, user feedback mechanisms, and quantitative experiments to further evaluate the effectiveness of feature segmentation, similarity computation, and historical document retrieval. We also plan to explore visual analytics methods for temporal evolution, multi-artifact groups, and multi-level evidence chains.

\bibliographystyle{ACM-Reference-Format}
\bibliography{references}

\end{document}